\pdfoutput=1
\documentclass[letterpaper,twocolumn,10pt]{article}
\usepackage{usenix2019_v3}
\usepackage{xcolor}
\usepackage{graphicx}
\usepackage{booktabs}
\usepackage{amsmath}
\usepackage{xspace}
\usepackage{wrapfig} %
\usepackage{enumitem}
\usepackage{float}
\usepackage{url}
\graphicspath{{figures/}{figures/archive/}}
\newcommand{\sys}{Downshift\xspace}
\newcommand{\observation}[2]{\par\smallskip\noindent\colorbox{gray!15}{\parbox{\dimexpr\linewidth-2\fboxsep\relax}{\textbf{Observation \##1.} #2}}\par\smallskip}

\makeatletter
\def\@maketitle{\newpage\null\vskip 0.15in\begin{center}{\Large\bf \@title \par}\vskip 0.18in{\lineskip .4em\begin{tabular}[t]{c}\@author\end{tabular}\par}\end{center}\par\vskip 0.2in}
\renewcommand\paragraph{\@startsection{paragraph}{4}{\z@}{1.5ex \@plus .5ex \@minus .2ex}{-1em}{\normalfont\normalsize\bfseries}}
\makeatother
\title{Downshift: Dynamic KV Cache Quantization to Avoid Preemption in LLM Serving}

\author{
{\large Tianle Zhou$^{1*}$\quad Yang Zhang$^{2*}$\quad Tianyu Wu$^{1*}$\quad Zhuohan Wang$^{1*}$}\\
{\large William Nixon$^{3}$\quad Zhaoyuan Su$^{4}$\quad Juncheng Yang$^{1}$}\\[1.2ex]
$^1$Harvard University\quad $^2$University of California, San Diego\quad $^3$University of Chicago\quad $^4$Snowflake AI Research\\[0.6ex]
{\small $^*$Equal contribution}\\[0.6ex]
{\small\ttfamily tianle\_zhou@g.harvard.edu, yaz124@ucsd.edu, lucaswu@fas.harvard.edu, zhuohan\_wang@g.harvard.edu,}\\
{\small\ttfamily williamn@uchicago.edu, alex.su@snowflake.com, juncheng@seas.harvard.edu}
}
\date{}

\begin{document}

\maketitle

\begin{abstract}

LLM serving engines batch requests on a GPU and cache each request's attention keys and values (KV) so later decode steps can reuse them. Bursty arrivals and unpredictable generation lengths can fill the KV cache midway through decoding, even when the requests fit at admission.
Today's engines, such as vLLM, cannot adapt the KV cache to such a burst.
They fix one KV datatype for the whole engine at startup and specialize their decode kernels and CUDA graphs to it, so they can absorb a burst only by preempting running requests, which stalls them.
Static KV cache quantization avoids some preemptions, but it lowers output quality even at light load and can still exceed the decode latency limit due to high arithmetic intensity.

We argue that an LLM serving engine should treat the KV datatype as a system primitive that it can change for running requests.
We present \sys, which adapts the KV precision of running requests to memory pressure and decode latency.
Its nested INT8 format frees memory blocks in place by dropping low-order bits, down to INT4 or 2-bit codes, within one decode step, and its mixed-precision attention kernel keeps decoding the whole batch under the same CUDA graph.
As pressure subsides, \sys writes new KV pages at higher precision.
Optional deferred verification uses spare compute to check provisional tokens against the INT8 base.
We implement \sys on vLLM~0.26.
Across five models and three workloads on RTX PRO 6000, H100 and H200, \sys reduces the latency service-level objective (SLO) miss rate by 54\% and 89\% compared to static FP8 KV and BF16 KV, respectively.
On the agentic workload with Qwen3-8B, \sys cuts the SLO miss rate from 27\% with FP8 offloading to 1\% under the same host-memory budget.
With alternating bursts and light load, \sys with deferred verification preserves INT8 outputs while meeting the SLO for 99.6\% of requests.
\end{abstract}

\section{Introduction}

LLM serving engines such as vLLM and SGLang host many requests on the same GPU at once~\cite{vllm,sglang}.
An engine admits arriving requests into a running batch, runs one decode step for the whole batch at a time, and keeps the key and value vectors of every request in GPU memory as the KV cache.

Requests arrive at these engines in bursts, and the KV demand of a running batch grows in ways that are hard to predict at admission time.
When a burst pushes this demand past the KV pool, today's engines preempt running requests~\cite{vllm,sglang,llumnix,fastserve}.
Reasoning and agentic workloads make this worse.
A reasoning request generates thousands of tokens whose number is unknown when it is admitted, and its KV cache grows with every one of them, so for these workloads the KV cache, not the model weights, is the part of GPU memory that runs out first.
Looped language models, which keep a separate KV cache for every pass through their layers, make the swings several times larger~\cite{ouro}.
\begin{figure}[!t] %
  \centering
  \includegraphics[width=\linewidth]{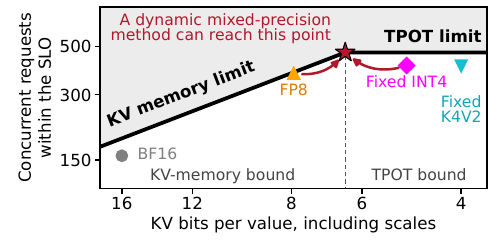}

  \caption{Peak concurrent requests within the SLO for Qwen3-8B on one RTX PRO 6000 at fixed KV datatypes (BF16 and FP8 under Azure code arrivals, fixed INT4 and K4V2 under BurstGPT arrivals). The KV memory limit is the number of requests whose KV fits in the pool, and the TPOT limit is the number that one decode step can serve within the 100\,ms TPOT SLO. The star marks the ridge point where the two limits meet, at about 6.4 bits per value. The arrows show how changing precision at run time would move FP8 and fixed INT4 toward it.}
  \label{fig:bits-limits}
\end{figure}
\begin{figure*}[t]
  \centering
  \includegraphics[width=\textwidth]{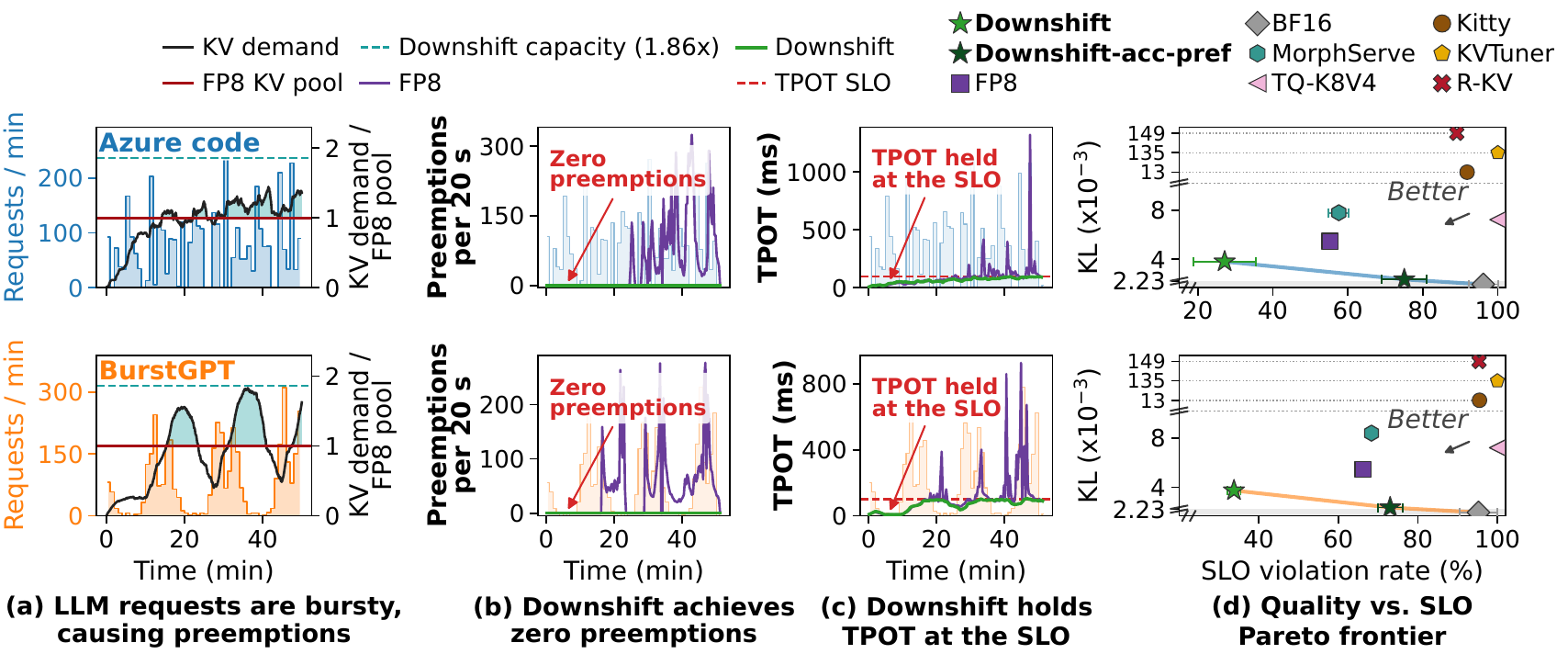} %
  \caption{\sys under bursty reasoning traffic (Qwen3-8B on one RTX PRO 6000, Azure code and BurstGPT arrivals). \textbf{(a)} Requests arrive in bursts. KV demand rises above the stock FP8 pool during each burst. Yet it can reasonably be held with a lower-precision KV dtype. \textbf{(b)} Stock vLLM handles each burst by preempting running requests, while \sys lowers the precision of their KV in place and avoids preemption. \textbf{(c)} Without preemption, \sys keeps mean TPOT near the SLO while stock LLM serving engines (vLLM here) encounter spikes. \textbf{(d)} \sys has the fewest SLO violations and \sys-acc-pref keeps the quality of its INT8 base, which is close to that of BF16 KV, so together they form the quality--SLO frontier.}
  \label{fig:e2e-main}
\end{figure*}

When the KV pool runs out in the middle of a batch, today's engines would discard some requests' KV cache and recompute it later, or swap it to host memory and copy it back. In both cases, the request produces no tokens until its cache is restored.
The stall grows with the context.
Recomputing a 32K-token request on an RTX PRO 6000 serving Qwen3-8B stalls it for 2.8\,s, about 60 decode steps (Figure~\ref{fig:reclaim-cost}).
Under bursty traffic, vLLM preempts requests in waves, and the stalls push the time per output token far past the SLO (Figure~\ref{fig:e2e-main}b,c).
Evicting tokens instead keeps the request running, but later tokens can no longer attend to the evicted context, which can change the answer~\cite{h2o,streamingllm,rkv}.

The memory that these bursts need is modest.
Across the busiest hours of BurstGPT with reasoning-length outputs, 99\% of the overload episodes need at most twice the KV pool (\S\ref{sec:motivation}).
An engine needs a way to take memory back from running requests within one decode step, without stopping those requests and without changing their answers.

At a fixed KV precision, a serving engine can run out of cache capacity during a burst and preempt running requests.
Lowering precision reduces the bytes stored per token and makes room for more requests, but fitting a larger batch in memory does not mean the engine can decode it within the latency budget.
For example, the fixed INT4 and K4V2 (4-bit keys, 2-bit values) configurations in Figure~\ref{fig:bits-limits} reach similar concurrency even though K4V2 stores fewer bits per value.
As the workload changes, either KV cache capacity or decode latency can become the tighter constraint.%

\textbf{We argue that an LLM serving engine should treat the KV datatype as a system primitive when it constructs, uses and manages the KV cache.}
When a burst arrives, such an engine lowers the precision of running requests instead of preempting them, and it writes new KV at a higher precision again once the burst has passed.

We therefore propose \sys.
It stores the KV cache of every request in a nested INT8 format whose high-order bits already form valid INT4 and 2-bit codes, so the engine lowers the precision of a request by dropping bits it has already stored, an operation we call \emph{demotion}.
Demotion returns whole blocks to the allocator in place, and the mixed-precision kernel reads the remaining KV under the same CUDA graph. When demotion frees enough blocks to cover a shortfall, the engine can retry the allocation without preempting a request.
\sys keeps KV at INT8 until running requests outgrow the pool or slow down decoding, and lowers its precision then.
It therefore does not have to guess the length of a request at admission.
ElasticKV~\cite{elastickv} also keeps a request decoding at lower KV fidelity, but it demotes FP16 KV in a single copy-based step when blocks run short, and by its own measurements it does not beat a static FP8 cache in latency or throughput.
\sys starts from INT8, demotes in place across three precisions under memory or latency pressure, and meets the SLO for more requests than FP8.

This paper makes four contributions.
\begin{itemize}[leftmargin=*,nosep]

  \item We show that under fixed-precision serving either the KV capacity or the SLO limits how many requests an engine can serve concurrently, and that the binding limit changes with the load, motivating runtime adaptation of KV precision (Figure~\ref{fig:bits-limits}, \S\ref{sec:motivation}).

  \item We propose treating the KV datatype as a system primitive of LLM serving engines and realize it in \sys (\S\ref{sec:design}).
  \item We design deferred verification on top of this primitive. It keeps every emitted token of a request identical to that of the INT8 base, even after the KV cache of the request has been lowered to INT4 or K4V2 (\S\ref{sec:dv}).
  \item We implement \sys in vLLM and show on five models and three workloads that its default configuration lies on the Pareto frontier of SLO violations and output quality among all compared systems, with fewer SLO violations than FP8 in every combination (\S\ref{sec:eval-e2e}).
\end{itemize}

Lowering precision can still change the output.
About 1\% of the tokens of a demoted request differ from those that the INT8 base would produce, and a token cannot be taken back once the server has emitted it.
For deployments that need the output of the base precision, \sys offers \emph{deferred verification}, which holds the tokens decoded at lower precision and releases them only after re-checking them at INT8 precision.
Verification runs in the compute that is left idle once a burst passes, so it suits workloads in which bursts are followed by light workloads (\S\ref{sec:dv}).

We implement \sys on vLLM~0.26 and evaluate it with five models, including a looped transformer, on three GPU types and three production workloads.
On an RTX PRO 6000, \sys has fewer SLO violations than FP8 in all 15 model-workload combinations, and its KL divergence to BF16 KV is lower than FP8's across all scenarios.
On the agentic workload, which replays one week of agent sessions from FreeInference, \sys misses the SLO for 1\% of Qwen3-8B requests, against 27\% for FP8 that offloads to the same host memory.
The gains carry over to the H200.

\section{Background and Motivation}
\label{sec:motivation}

Quantization is the standard way to host more requests with static memory. Weight quantization is well studied and is fixed before serving starts. KV quantization is also chosen once, as an engine-wide KV datatype set at startup, for example FP8 in vLLM~\cite{vllm}. The decode kernel and the CUDA graphs that the engine captures for it are specialized to that datatype. Changing the KV datatype of a running request would therefore need new kernel support and a graph recapture, and today's engines do not do it.

\subsection{KV Overload Is Bursty and Shallow}
In continuous-batching engines, requests are admitted without enough prior knowledge of the expected length. Because KV-cache consumption scales linearly with sequence length, a batch that fits comfortably at admission can still exhaust the GPU KV pool mid-decode, forcing the scheduler to preempt running requests.

Usually, online KV overload is transient and shallow. We measure peak normalized KV demand across the 73 busiest hours of BurstGPT with reasoning-length outputs, with the FP8 pool sized per hour. We find that across 165 overload episodes, 96\% stay within $1.6\times$ of the pool capacity and 99\% stay within $2.0\times$. Therefore, the vast majority of the preemptions can be resolved with a temporary 1.6$\times$--2.0$\times$ elastic buffer during brief demand spikes.

\textbf{Looped language models make this pressure more severe.}
Since late 2025, several looped models have been released, including Ouro~\cite{ouro}, Nanbeige4.2~\cite{nanbeige42}, Dory~\cite{dory}, SenseNova-Loop~\cite{sensenovaloop} and Inkling~2~Mini~\cite{inkling2mini}.
A usual implementation of the models would keep a separate KV cache for every loop over the layers, so the KV of each token grows with the number of loops.
Ouro-1.4B, for example, stores four times the KV per token of Qwen1.5-1.8B, which has the same 24-layer body.
For the same requests, the KV demand of the looped model therefore swings four times as far.

\subsection{Reclaim Costs Latency or Accuracy}

\label{sec:runtime-methods}

Engines usually use recomputation or CPU swapping to reclaim the memory. Both pause a request and either discard its KV cache or move it to host memory. Before the request can produce another token, the engine must rebuild the discarded cache or copy it back to the GPU. Methods like token eviction offer finer-grained relief~\cite{h2o,streamingllm,kvcompress,rkv}.
The request keeps decoding, but later tokens can no longer attend to the evicted positions.
We measured this with a KV-Compress-style eviction policy~\cite{kvcompress} ported to vLLM on the MLPerf DeepSeek-R1 prompts.
At the same load, its accuracy was 29 points lower than that of \sys on average over Qwen3-4B, Olmo-3-7B-Think and Ouro-1.4B.

Neither kind of handler keeps both the request running and its answer intact.

\subsection{Two Limits for Fixed Datatypes}
\label{sec:obs-prefix}
A single KV datatype cannot serve bursty load well, because it runs into one of two limits.
A high-precision cache fills the KV memory first and forces the engine to preempt.
A low-precision cache leaves memory free, but the batch grows until each decode step reaches the TPOT budget.
From then on, saving more bits serves no more requests and only lowers the output quality.
An admission gate cannot avoid this limit, because the engine does not know at admission how long a request will grow.
If the gate admits requests by the current step time, the running requests later grow and push the step time past the budget.
If it leaves room for that growth, it holds back requests that the GPU could have served.
An engine can stay within both limits only by compressing the KV of running requests online, as their growth runs into either limit.

Figure~\ref{fig:bits-limits} shows both limits.
To avoid counting high concurrency during periods of poor service, we report the peak number of running requests from one-minute windows in which at least 90\% of arrivals met both latency targets (\S\ref{sec:setup}).

The two estimated limits intersect at about 6.4 bits per value.

Applying the decode analysis of prior work~\cite{pope2023scaling,yuan2024llmviewer,qserve,pang2025batching} to these two limits, the ridge point moves to fewer bits on GPUs with more compute and bandwidth, on models that store more KV per FLOP, as well as when the running requests grow longer.
The requests change while the engine runs, and the GPU and the model change from one deployment to another, so a fixed datatype cannot meet the ridge point most of the time.
\textbf{We therefore need an online method that can adjust the KV bits at run time to reach this point.}

\observation{1}{A KV cache held at one datatype runs into one of two limits: the KV memory limit for high precision or the TPOT budget for low precision. In this roofline model, the "ridge point" that serves the most requests moves with the requests being served. Serving bursty load therefore needs to change the precision of running requests at run time.}

\subsection{Engines Lack Multi-Datatype KV Support}
\label{sec:obs-support}
A natural way to implement this method is to lower the KV precision of running requests.
INT8 is a good base format for this, for two reasons.
First, it costs little accuracy~\cite{qllmeval,kvtuner,llmc,wkvquant,quantspec,lmdeploy,intactkv,cachegen,llmqat,spinquant,mikv}.
INT8 also nests lower precisions.
With an aligned quantizer, the four most significant bits of an INT8 code already form a valid INT4 code, and the two most significant bits form a valid 2-bit code (\S\ref{sec:nested}).

Today's serving engines cannot use this nesting, because they hold one KV datatype per model and manage its memory in fixed-size blocks~\cite{vllm,sglang}.
Converting a running request from INT8 to INT4 in such an engine means re-quantizing it.
A straightforward conversion reads the request's KV entries and writes their INT4 form into a new buffer.
The copy is fast in our measurements (Figure~\ref{fig:reclaim-cost}), but it needs destination space before the source blocks can be freed, and when the KV pool is full even that first allocation can fail.

Dropping the low bits in place avoids the copy, but paged engines reclaim memory only in whole blocks~\cite{vllm}. Current serving engines require a reallocation before such a block can be reclaimed.

\label{sec:obs-graph}
The attention kernel must also be able to read the converted cache
alongside requests that still use INT8. 
The paths we tested for switching formats, restarting the engine or
recapturing its CUDA graphs, took 27--30\,s
in our measurements. With either path, changing the format
for one request stalls the rest of the batch.

Because the lower formats are prefixes of the INT8 code, one kernel could read every page from whichever bits remain, if it finds them through per-page metadata instead of a fixed layout.

\observation{2}{The high-order bits of an INT8 code already form valid INT4 and 2-bit codes, so a running request can lower its precision by dropping bits. Today's engines hold one KV datatype per model and reuse memory only in whole blocks. Pages of different precisions must also be read by the same captured decode kernel, because restarting the engine or recapturing its CUDA graphs takes 27--30\,s.}

\label{sec:obs-output}
Even if the engine can reclaim blocks within a decode step, reducing KV precision can change the next token.
Quantized models flip up to 13.6\% of MMLU answers while their accuracy stays nearly unchanged~\cite{flips}, and BF16 rounding alone makes over 90\% of greedy MATH500 outputs diverge across hardware and batch configurations~\cite{fp32death}.
Demotion behaves the same way.
When we recompute the tokens of demoted Qwen3-8B requests with their INT8 KV, about 1\% of them change.
A changed token cannot be taken back once the server has emitted it, because every later step is conditioned on it.

\observation{3}{Lowering KV precision would change a small share of tokens, and every later token is conditioned on them, so a request's output comes to depend on the memory pressure it happened to meet. Deployments that need the output of the configured precision, for example for reproducible evaluation, must hold the tokens decoded at lower precision and release them only after checking them against the restored KV.}

\section{Design}

\label{sec:design}

\subsection{Overview}
\label{sec:overview}
\begin{figure}[t]
    \centering
    \includegraphics[width=\columnwidth]{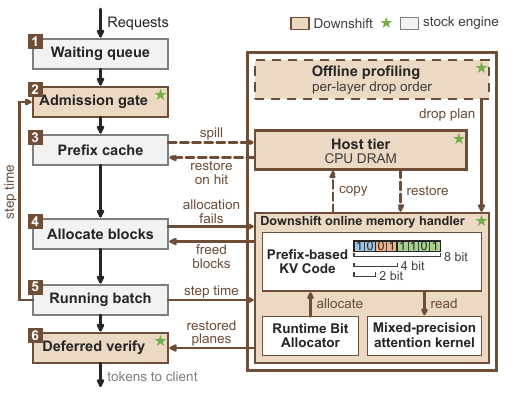} %
    \caption{The life cycle of a request in an LLM serving engine with \sys. A request passes the six engine steps on the left. \sys adds the KV dtype as a system primitive of LLM serving and makes the compute, storage, and read paths of vLLM KV-dtype oriented, shown on the right. Brown arrows show how \sys interacts with the engine steps.}

    \label{fig:maingraph}
\end{figure}

\sys treats the KV datatype as a system primitive of KV cache management.
Each request's KV cache carries a precision attribute that the engine can modify while the request keeps decoding, and lowering it is called a \emph{demotion}.
A demotion returns the freed blocks to vLLM's free pool well within one decode step (Figure~\ref{fig:reclaim-cost}), so the KV cache manager gains a second way to reclaim memory besides preemption, which keeps the request running.
Figure~\ref{fig:maingraph} shows the design, which separates the mechanism that makes demotion cheap from the policy that decides when to use it.

\paragraph{Nested format.} Every request's KV cache is stored in a nested format (\S\ref{sec:nested}) whose 8-bit code already encodes the INT4 and K4V2 representations, so that demotion avoids re-quantization. Physically, the format stores the bits that are dropped together in the same vLLM blocks, so a demotion returns whole blocks to the free pool.
\paragraph{Mixed-precision attention kernel.} A fused attention kernel (\S\ref{sec:kernel}) reads every page at its current precision through per-page descriptors. The kernel is designed so that demoting some KV pages does not force a CUDA-graph recapture.

On top of this primitive, the pressure controller (\S\ref{sec:controller}) follows the policy, deciding when to demote, whom to demote, and to which precision. The demotion order is calibrated offline based on the accuracy cost of quantization, because the accuracy loss differs among model layers.
\sys-acc-pref adds deferred verification (\S\ref{sec:dv}), which holds the tokens of a demoted request as provisional. When the pressure is gone, or the engine has room for verification, it restores the dropped bits from a host mirror at checkpoints and runs a forward pass to verify the tokens generated at lower precision.

\subsection{Nested KV Format}\label{sec:nested}\sys quantizes each completed KV page once using an aligned method that supports multiple precisions. It uses KIVI's asymmetric grouping~\cite{kivi}. For keys, each channel shares a scale and zero point across the 32 tokens in a page. For values, each token has a separate scale and zero point for each group of 32 channels. Each group stores its scale and zero point in FP16.

Given an element \(x\) and its group's scale \(s\) and zero point \(z\),
\sys computes an unsigned 8-bit code
\begin{equation}
c_8 = \operatorname{clamp}\!\left(
  \operatorname{rint}\!\left(16\frac{x-z}{s}+7.5\right),
  0,255\right).
\end{equation}
The four most significant bits form a valid 4-bit code for both keys
and values. Values also support a 2-bit code formed from their two
most significant bits. At demotion time, the prefix of the original code is kept (e.g., from 10110110 to 1011). So the kernel can continue to treat the left prefix as a complete quantized INT4 code. The first demotion retains the four most significant bits of each key and value code. Under further pressure, K4V2 retains the four-bit key code and the two most significant bits of the value code, dropping the lower two bits of the four-bit value code. With equal numbers of key and value elements, this representation averages 3 bits per element. 

\paragraph{Physical layout.}\label{sec:layout}

\sys stores the complete 8-bit KV codes across three planes.
BASE contains the retained key and value prefixes, together with
their scale and zero-point metadata. VMID contains the next two
bits of the value codes, while REFINE contains the four low bits
of both key and value codes. An INT8 page uses all three planes,
an INT4 page retains BASE and VMID, and a K4V2 page retains
only BASE. The planes are packed in 256-byte units into KV
blocks. A logical page descriptor points to the BASE and lower-bit
storage needed by the attention kernel.

\begin{figure}[t]
    \centering
    \includegraphics[width=\linewidth]{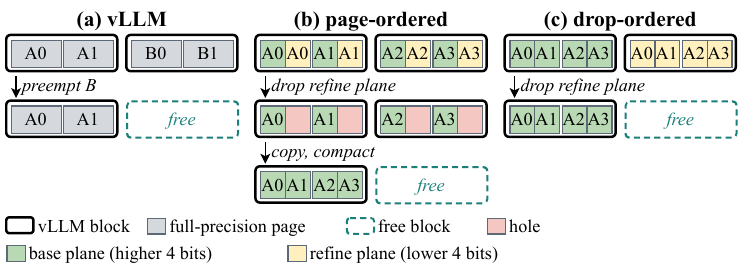}

    \caption{Reclaiming KV memory from running requests. (a) vLLM must preempt a request. (b) Page-ordered storage can leave retained data in a block after low bits are dropped, and the block is reclaimed only after compaction. (c) Drop-ordered storage groups data by drop stage, so emptied blocks return to the free pool without copying, in 0.15\,ms at p50 per demotion in our Qwen3-8B serving runs. The diagram illustrates one reclaim.}
    \label{fig:layout}
\end{figure}

The nested format lets \sys discard low bits without re-quantizing the remaining KV. Discarding bytes, however, does not necessarily make memory available to the scheduler, because a paged KV manager allocates and reuses whole blocks. If retained and discarded data share a block, the block cannot be returned until the retained data are moved elsewhere. Such compaction adds extra data movement, especially when the memory pool is under pressure (Figure~\ref{fig:layout}b).

\sys instead organizes data with the offline-calibrated page dropping order (Figure~\ref{fig:layout}c). Each block is tagged with a running request under a drop-stage chain. In this way, the entries that can be discarded together are grouped on the same blocks. Since no extra fragmentation is created in this process, when a demotion empties a block, the allocator can return it to the free block pool directly.

\subsection{Mixed-Precision Attention Kernel}\label{sec:kernel}
After a demotion, the pages of one batch hold different precisions, and the next decode step must read them together without a new kernel or a new CUDA graph (Observation~2).
\sys therefore reads every page through one decode kernel, and per-page descriptors, not the kernel launch, decide how each page is read.

The kernel finds each page through three device-resident tables, one for each of the BASE, VMID and REFINE planes.
An entry holds the offset of the plane in 256-byte units, or $-1$ once the plane has been dropped, so each page and layer needs 12 bytes of descriptors.
The precision is uniform within a page and layer, so the kernel branches once per page rather than per thread, and the threads of a warp never diverge on precision.
It rebuilds each code from the planes that remain and fills a dropped plane with the midpoint of its quantization cell, so a page without its REFINE plane is read exactly as an INT4 page, with no re-quantization.
Under grouped-query attention, each KV page is loaded once and shared by all query heads of its group.
Prefill takes a separate path that dequantizes the pages and runs FlashAttention-2~\cite{flashattention2}.

The tables stay at fixed device addresses.
A demotion edits the host copy of the affected entries and issues a non-blocking copy of the changed table to the device outside graph capture, the REFINE table for a demotion to INT4 and the VMID table for a demotion to K4V2.
The captured kernel reads the new offsets from the same addresses in the next step, so a demotion never forces a CUDA-graph recapture.

The kernel also returns the same result for a request in any batch.
It splits a request's pages across thread blocks by the request's own length alone, so the attention output of a request is bitwise identical across batch sizes from 1 to 128.
Deferred verification relies on this property, because it recomputes a request's tokens in a different batch from the one that first decoded them (Section~\ref{sec:dv}).
Reading through descriptors costs little.
On an H200, the kernel takes 14--27\% less time to read INT4 and K4V2 pages than FlashAttention-3~\cite{flashattention3} takes for FP8 pages, and stays within 10\% of it for INT8 pages.

\subsection{Pressure Controller}\label{sec:controller}

 \sys also uses a controller that decides when to demote, which requests to
select, and what precision to choose. Essentially, \sys retains
the vLLM scheduler and adds hooks for memory pressure, latency control, and admission control.
Together, the three hooks balance the KV memory limit and the KV compute limit from Section~\ref{sec:motivation} as load changes, and keep the engine near the ridge point between them (Figure~\ref{fig:bits-limits}).
Demotions keep running requests off the memory limit, and the admission gate keeps the batch from growing past the KV compute limit.

\paragraph{Memory pressure hook.}
Requests allocate blocks normally while enough free blocks are available.
When a running request fails to allocate, \sys computes the block shortfall and reclaims blocks from other running requests by demoting them.

\sys follows a policy to decide whether a request can be demoted: 1. it is decoding, 2. it is not the request that failed to allocate, 3. it still sits above the deepest rung, and 4. it was not resumed within the last 64 steps.
The controller first looks for a single eligible request that can cover the shortfall alone.
If there is none, it demotes the requests that free the most blocks until the shortfall is covered.
If even all eligible requests together cannot cover it, demoting them would not avoid a preemption, so the controller demotes none of them and lets vLLM preempt as usual.

\paragraph{Latency control hook.}
The controller also demotes requests when decoding slows down, before the pool runs out.
The freed space lets the engine host more requests within the SLO.
The hook starts when the smoothed decode step time exceeds 60\% of the 100\,ms TPOT budget.
It first demotes running requests to INT4, and moves on to K4V2 if decoding stays slow.
Once decoding is fast again, the controller raises the precision of newly written pages one rung at a time.
It waits much longer before raising the precision than before lowering it, so the precision does not swing back and forth.

\paragraph{Admission hook.}
An admission gate keeps its own moving average of decode step time
and closes when it exceeds 95\,ms. While the gate is closed, waiting
and preempted requests stay in the queue, and they are admitted again
once the average falls to 90\,ms or no request is running. 

\paragraph{Host tier.}
On workloads that reuse context across turns, \sys can keep evicted prefix-cache pages in host memory.
When the prefix cache evicts a page of a finished or preempted request, \sys copies it to a pinned host buffer at its current precision, so a demoted page moves only the bit planes it still holds.
Pages of running requests are never spilled.
When a waiting request finds part of its prefix in host memory, \sys copies those pages back to the GPU as ordinary cached pages at the same precision.
Restoring never demotes or preempts another request.
Deferred verification and the host tier are not used together.

\subsection{Deferred Verification}
\label{sec:dv}

\begin{figure}[t]
  \centering
  \includegraphics[width=\linewidth]{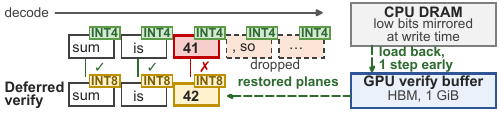}
  \caption{Deferred verification. A demoted request keeps decoding at INT4, and its tokens stay provisional. One step before verification, \sys copies the low-order bits mirrored in host memory into a GPU buffer, and the verify pass recomputes the span at INT8. Matching tokens are kept. At the first mismatch \sys takes the INT8 token and drops the rest of the span.}
  \label{fig:dv-mech}
\end{figure}

Demotion can change a request's output. For users who require the
same output as the base INT8-KV engine, \sys provides an
optional deferred verification (DV) mode (Figure~\ref{fig:dv-mech}). Whenever the codec
writes a KV page, \sys mirrors its VMID and REFINE planes to
pinned host memory on a side stream.

A decode step becomes provisional when it reads a page without
its REFINE plane. The resulting tokens are fed back into the model
so decoding can continue, but they are held from the client until
verification. While a request is provisional, a stop token, an EOS token or its length limit takes effect only after verification.

\sys groups provisional tokens into spans. A span ends at the
first of four events: 1. the top-1 to top-2 logit margin falls below
0.5 nat, 2. decoding reaches a page boundary, 3. a stop is reached, or 4. 
memory pressure drops. A span contains at most $L=32$ tokens.
At the checkpoint, the scheduler rolls the request back to the
start of the span and schedules its positions as a teacher-forced
multi-row request in the next decode batch, alongside ordinary
decode rows. Verification requires no re-prefill and uses the
same FULL CUDA graph and decode kernel as a normal decode step.

To restore the base KV for verification, \sys reserves a 1\,GiB
HBM buffer outside vLLM's KV pool. One step before verification, \sys asynchronously copies
the mirrored VMID and REFINE planes from host memory into the
buffer. For the verification step, the corresponding descriptor
rows point to these restored planes, allowing the decode kernel to
read the base INT8 KV. By default, \sys also promotes the verified
request back to INT8. It obtains blocks from the free pool or, if
none are free, by demoting other running requests through the
controller (Section~\ref{sec:controller}). If no blocks can be
obtained, verification uses the buffer copy and the request
remains demoted.

\sys accepts the longest prefix of the span for which each
provisional token matches the INT8 argmax. At the first mismatch,
it substitutes the INT8 argmax, discards the remaining provisional
suffix, and resumes decoding from the corrected prefix.
DV also covers sampled requests. For these, \sys samples each token by adding Gumbel noise to the logits after temperature, top-$k$ and top-$p$ filtering and taking the argmax.
The noise depends only on the request's seed, the token position and the vocabulary index, so the verify pass reproduces the token that the INT8 engine would have sampled, and \sys compares each provisional token with that token instead of the INT8 argmax.

\section{Evaluation}%

\subsection{Setup}
\label{sec:setup}

\paragraph{Testbed.}
We run every experiment on a single GPU of one of three types.
Our main platform is the NVIDIA RTX PRO 6000 Blackwell Max-Q (96\,GB GDDR7, 300\,W), which connects to the host over PCIe~5.0.
We repeat the main experiments on two Hopper GPUs, the H100 (80\,GB HBM3) and the H200 (141\,GB HBM3e).
We built \sys on vLLM~0.26.\footnote{Parts of the implementation were written with AI coding agents. The authors designed the system, reviewed the code, and validated it with the experiments in this paper.}

\paragraph{Models.}
Table~\ref{tab:models} lists the five models.
Qwen3-8B~\cite{qwen3} with FP8 weights is our main model.
Qwen3-4B~\cite{qwen3} and R1-Distill-Llama-8B~\cite{deepseekr1} use grouped-query attention, Qwen1.5-1.8B~\cite{qwen15} uses multi-head attention, and Ouro-1.4B~\cite{ouro} is a looped model.
For the other models, we size the pool from the KV demand of stock FP8 to create the real memory pressure.

\begin{table}[t]
  \centering
  \footnotesize
  \setlength{\tabcolsep}{2.5pt}
  \caption{Models. KV is per token over all layers in KiB. FP8 KV is half of BF16, and \sys's INT8 base includes its quantization scales. Pool is the KV pool in GiB on the RTX PRO 6000 for the coding and chat workloads.}%
  \label{tab:models}
  \begin{tabular}{@{}llrrrr@{}}
    \toprule
    Model & Attention & Layers & BF16 & INT8 & Pool \\
    \midrule
    Qwen3-8B & GQA-8 & 36 & 144 & 81 & 75.2 \\
    Qwen3-4B & GQA-8 & 36 & 144 & 81 & 13.4 \\
    R1-Distill-Llama-8B & GQA-8 & 32 & 128 & 72 & 14.5 \\
    Qwen1.5-1.8B & MHA-16 & 24 & 192 & 108 & 39.5 \\
    Ouro-1.4B & MHA-16 (looped) & 96 & 768 & 432 & 36.3 \\
    \bottomrule
  \end{tabular}
\end{table}

\paragraph{Workloads.}
We use three workloads.
Two of them replay the arrival times of production traces, the Azure LLM inference trace for code completion~\cite{splitwise} and the conversation log of BurstGPT~\cite{burstgpt}, which records Azure OpenAI chat traffic, and we name these workloads after their traces.
Both traces were recorded before reasoning models and have short outputs, so we keep only their arrival times and send reasoning requests at those times.
The requests are prompts from the MLPerf Inference DeepSeek-R1 benchmark~\cite{mlperf}, which mixes MMLU-Pro, AIME, MATH-500 and GPQA questions.
Each model generates its own reasoning output with greedy decoding, up to 8,192 tokens for Qwen3-8B and 4,096 tokens for the other models.
Qwen1.5-1.8B is not a reasoning model, so it serves LongWriter prompts~\cite{longwriter} with their reference output lengths instead.
To expose each system to rising pressure, we replay each trace as a staircase of three 1,000-second steps.
Each step replays the same trace window at a higher rate, from the rate at which stock FP8 starts to preempt up to 1.2 times that rate, so the bursts of the trace are kept.
We score the requests that arrive after the first 300\,s of each step.

The agentic workload replays one week of agent sessions from FreeInference~\cite{freeinference}.
Each session, including the subagents it starts, runs as a closed loop that sends a turn only after the previous response returns and the recorded tool time has passed, so later turns reuse earlier context through the prefix cache.
We replay the recorded prompt and output lengths and the prefix structure of every turn.
We set the session start rate where stock FP8 starts to preempt, and for some models also at a deeper level.
Each run lasts 36 minutes, and we score the requests that arrive after the first 4 minutes.

\paragraph{Baselines.}
We compare \sys with three groups of systems at the same KV memory.
The first group is stock vLLM.
It stores KV in BF16, FP8 or INT8, or in TurboQuant's 4-bit and K8V4 formats~\cite{turboquant}, and it handles memory pressure by preempting requests and recomputing them later.
On the agentic workload we also run FP8 with vLLM's CPU offloading connector and a 64\,GiB host buffer, which copies evicted KV blocks to host memory and reloads them on a prefix hit.
The second group adapts precision at run time.
MorphServe~\cite{morphserve} swaps whole layers to quantized weights and turns the freed memory into KV blocks as pressure rises.
The third group compresses KV with a fixed policy. We compare with KVTuner~\cite{kvtuner} which assigns each layer a KV precision offline, Kitty~\cite{kitty} which stores KV at 2 bits and keeps the most salient key channels at 4 bits, and R-KV~\cite{rkv} that keeps at most 1,024 tokens of each reasoning request and evicts redundant ones.
We port MorphServe, KVTuner, Kitty and R-KV to vLLM~0.26.0 following each paper's algorithm description.
We also evaluate \sys-acc-pref, which adds deferred verification so that every token it emits matches decoding at the INT8 base precision.

\paragraph{Metrics.}
We measure serving performance as SLO attainment, the fraction of arriving requests whose time to first token (TTFT) is at most 2\,s and whose mean time per output token (TPOT) is at most 100\,ms.
Requests that wait in the queue, including those held back by the admission gate, count as misses if their first token arrives after 2\,s or not at all.
The 100\,ms bound is the MLPerf server limit for Llama-3.1-8B, a model of the same size as ours, and the most common TPOT bound in prior serving work~\cite{distserve,sarathi,mooncake}.
Task accuracy can hide the damage that compression does.
Dutta et al. find that compressed models keep the accuracy of the base model while many individual answers flip between correct and incorrect~\cite{flips}.
Models with many flips also write worse free-form answers, and the KL divergence to the base model tracks the flips closely.
Our main quality metric is therefore the KL divergence between the next-token distribution of each system and that of BF16 KV.
We compute it with teacher forcing over 35,568 positions of four long Qwen3-8B reasoning traces and report it above the run-to-run KL of BF16 itself.
For systems whose precision changes during a run, namely \sys and MorphServe, we weight the KL of each precision state by the share of KV the run held in that state.

\begin{figure*}[t]
  \centering
  \includegraphics[width=\textwidth]{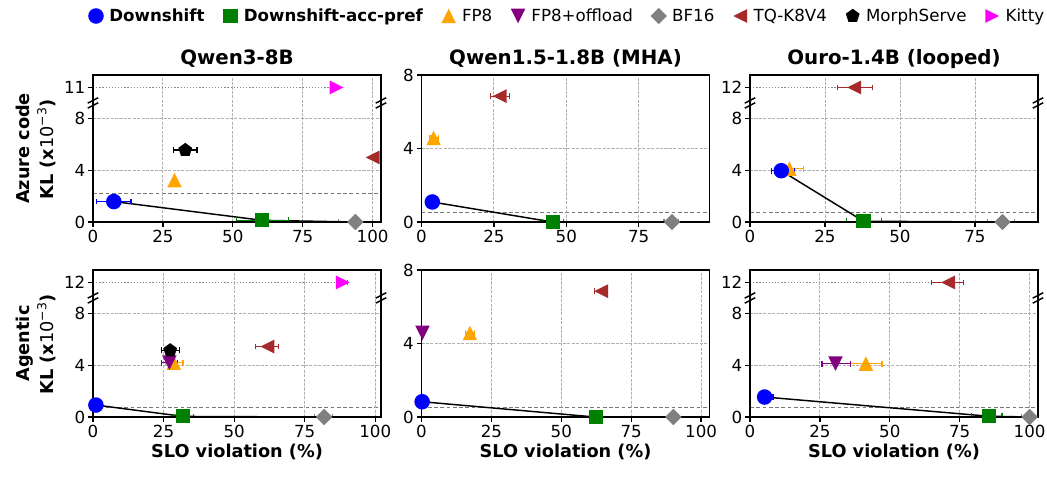} %
  \caption{SLO violation and output quality on one RTX PRO 6000 for three models on Azure code and the agentic workload. Each panel plots the KL divergence to BF16 KV, above the run-to-run KL of BF16 itself, against the share of requests that miss the SLO, so lower left is better. The black line marks the Pareto frontier, and the dashed grey line marks the run-to-run KL of BF16. For Qwen3-8B on Azure code we leave out the highest load step, at which no system meets the SLO for 90\% of requests (Figure~\ref{fig:steps} shows the full load range). On the agentic workload \sys uses its host tier, and FP8+offload offloads to the same amount of host memory.}
  \label{fig:rtx-slo}
\end{figure*}

\subsection{End-to-End Serving}
\label{sec:eval-e2e}

Figure~\ref{fig:rtx-slo} compares \sys with the baselines on one RTX PRO 6000 for three models on Azure code and the agentic workload.

Across all 15 combinations of model and workload, \sys has fewer SLO violations than FP8, and its KL divergence to BF16 KV is lower than that of FP8 in every one.
Averaged over the 15 combinations, \sys misses the SLO for 10.4\% of requests, against 22.8\% for FP8 and 93.8\% for BF16.

\paragraph{Across GPUs, models and request lengths.}
We observe that different fixed datatypes come close to the Pareto frontier on different GPUs, models and request lengths, as the moving ridge point of \S\ref{sec:obs-prefix} predicts.
TurboQuant's 4-bit format misses the SLO less often than \sys for Qwen1.5-1.8B and Ouro-1.4B on Azure code, but it misses the SLO for 29 to 65\% of their requests on the agentic workload.
FP8 with offloading nearly matches \sys for Qwen1.5-1.8B on the agentic workload on the RTX PRO 6000, but on the H200 it misses the SLO for 11.6\% of these requests against 0.2\% for \sys.
\sys lies on the Pareto frontier in all 20 combinations we measured on three GPUs, because no compared system has both fewer SLO violations and a lower KL divergence in any of them.

We use Azure code, BurstGPT and the agentic workload from FreeInference to test three different sources of KV pressure and how \sys performs under each.
In Azure code, the KV of long reasoning outputs grows during decoding and overflows the pool in bursts.
BurstGPT sends the same requests in sharper bursts.
In the agentic workload, the pressure comes from long context that each session reuses across its turns.
On Azure code, \sys misses the SLO for 7.5\% of requests at the two lower load steps, against 29\% for FP8 and 33\% for MorphServe.
On the agentic workload, \sys uses its host tier and misses the SLO for 1\% of requests, against 27\% for FP8 that offloads to the same amount of host memory.
Its host tier spills cached pages at their current, mostly demoted, precision, so it moves fewer bytes to host memory than offloading does.

\begin{figure}[t]
  \centering
  \includegraphics[width=\linewidth]{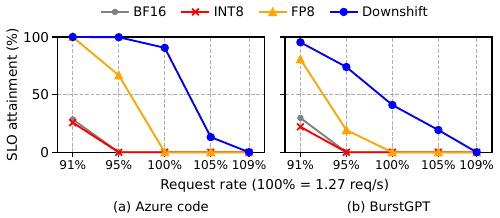} %

  \caption{SLO attainment of Qwen3-8B on one RTX PRO 6000 when the load rises in five 1,000-s steps on (a) Azure code and (b) BurstGPT, with the backlog of each step carried into the next. Each step gives its request rate as a percentage of 1.27\,req/s. \sys never preempts, while stock FP8 preempts more than a thousand times per step from the second step on.}
  \label{fig:steps}
\end{figure}

\paragraph{Under increasing load.}
We test Qwen3-8B on the two trace workloads with a finer granularity, using five load steps between 1.15 and 1.38\,req/s (Figure~\ref{fig:steps}).
Averaged over the five rates and both traces, \sys meets the SLO for 2.0$\times$ as many requests as FP8 and up to 11$\times$ as many as BF16 and INT8 KV, and it never preempts a request.
Its lead is largest at 1.27\,req/s, where FP8 meets the SLO for no request while \sys still meets it for 91\% of requests on Azure code.

\begin{figure}[t]
  \centering
  \includegraphics[width=\columnwidth]{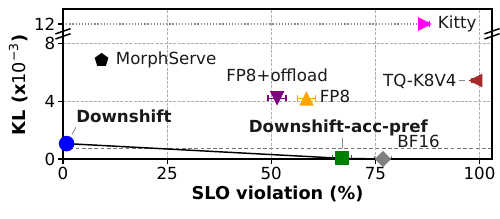} %
  \caption{SLO violation and output quality on one H200 serving Qwen3-8B on the agentic workload, plotted as in Figure~\ref{fig:rtx-slo}. Here \sys runs without its host tier.}
  \label{fig:h200-agentic}
\end{figure}

\paragraph{Other GPUs.}
The results carry over to Hopper.
On an H100, \sys has fewer SLO violations than FP8 in all ten combinations of model and trace workload, for example 2\% against 40\% on Qwen3-8B with Azure code and 0\% against 22\% with BurstGPT.
On an H200 serving Qwen3-8B on the agentic workload, \sys met the SLO for 99\% of requests, against 49\% for FP8 with offloading and 42\% for FP8 (Figure~\ref{fig:h200-agentic}).

\paragraph{Quality.}
Lowering KV precision moves the output distribution only slightly.
\sys pays this cost only for the requests it demotes during a burst, while a fixed low-precision cache pays it for every request at all times.
This shift does not show in final-answer accuracy, as Dutta et al. also observe for compressed models~\cite{flips}.
Held at one format without load, no rung of \sys, down to K4V2, is distinguishable from BF16 on the 404 MLPerf DS-R1 items for any of the four reasoning models.
Accuracy also holds on the outputs that \sys served under load.
We scored the requests completed by both \sys and FP8 in six pairs of serving runs of Qwen3-8B on Azure code and BurstGPT, including those of Figure~\ref{fig:steps}, and paired them by request.
The exact-match accuracy of \sys is within $-1.4$ to $+0.3$ points of that of FP8 in all six pairs, and five of the six 95\% confidence intervals contain zero.
On the remaining trace, \sys is within noise of FP8 with the admission gate and of its own INT8 base.
Demoted requests change their final answer about as often as switching from FP8 to INT8 KV does, while two runs of FP8 already differ on 11 to 17\% of answers because of batching.

\subsection{Why Demotion Beats Preemption}
\begin{figure}[t]
  \centering
  \includegraphics[width=\linewidth]{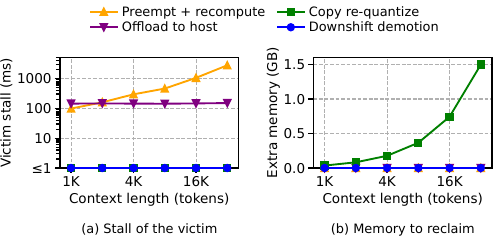} %

  \caption{Cost of reclaiming the KV memory of one running request on one RTX PRO 6000 serving Qwen3-8B, while 128 other requests keep decoding, for contexts of 1K to 32K tokens. (a) Extra delay of the reclaimed request. (b) Free KV memory that the reclaim must allocate first.} %
  \label{fig:reclaim-cost}
\end{figure}

\sys avoids preemption because a demotion reclaims memory without stopping the request and without allocating more memory.
Figure~\ref{fig:reclaim-cost} measures four ways to reclaim the KV memory of one running request on an RTX PRO 6000 serving Qwen3-8B, while other requests keep decoding (128 requests here).

Preemption frees the blocks of a request within 1\,ms, but the request then stalls until its KV cache is recomputed.
The stall grows with the context, from 98\,ms at 1K tokens to 2.8\,s at 32K tokens, which is about 60 decode steps.
Offloading the request to host memory keeps its stall at about 145\,ms, or three decode steps, at every length.

Offloading does not remove preemption under load either.
When Qwen3-8B serves Azure code at three times the base rate on an H200, offloading makes the engine preempt 28$\times$ as often as recomputation, and each affected request is preempted 113 times on average.
A demotion stalls the request by less than 1\,ms at every length, because the request keeps decoding on the bits that remain.

Re-quantizing a request by copy is also fast, taking 1.3--7.6\,ms without stalling the request, but it must allocate the INT4 blocks before it can free the INT8 blocks (Figure~\ref{fig:reclaim-cost}b).
To free 1.2\,GB from a 32K-token request it first needs 1.5\,GB of free memory, which the pool lacks exactly when reclaim is needed.
A demotion frees the same 1.2\,GB in place in about 4\,ms and needs no extra memory.

\subsection{Cost of Deferred Verification}
Deferred verification is designed for bursty load.
In such workloads, KV demand exceeds the KV pool for a few minutes, then falls and leaves the GPU with spare compute.

The cost of verification is thus a deliberate trade-off.

\begin{figure}[t]
  \centering
  \includegraphics[width=\columnwidth]{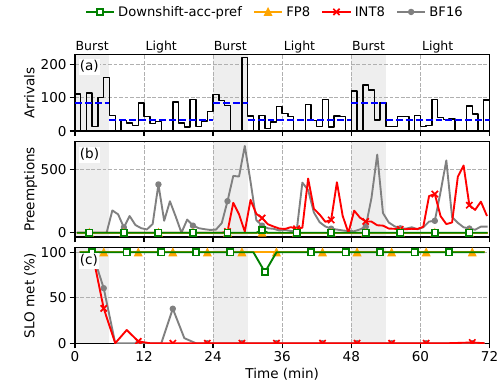} %
  \caption{\sys-acc-pref under absorbable bursts (Qwen3-8B on one RTX PRO 6000, three cycles of a 6-minute burst at 1.39\,req/s and an 18-minute light phase at 0.57\,req/s). (a) Arrivals per minute, with dashed phase means. (b) Preemptions per minute. (c) Share of requests that meet the SLO. \sys-acc-pref keeps outputs exact and meets the SLO for 99.6\% of requests while exact BF16 serving and stock INT8 collapse after the first burst. }
  \label{fig:dv-squarewave}
\end{figure}

Figure~\ref{fig:dv-squarewave} shows this trade-off on a bursty load that we build from the Azure code workload.
\sys-acc-pref meets the SLO for 99.6\% of requests, close to lossy FP8, while keeping every output identical to that of INT8.
Exact serving with BF16 or INT8 KV collapses after the first burst, because both fill their pools during the burst and can only preempt.
We also tested exactness directly. With vLLM's batch-invariant kernels and demotions injected at random steps, the outputs of \sys-acc-pref were bit-identical to those of the uninterrupted INT8 engine for all 300 test requests, with greedy decoding and with sampling at temperatures 0.6 and 1.0.

When pressure is sustained, there is no light-load phase for verification. Then \sys without deferred verification is the better choice.

\section{Ablations}\label{sec:ablations}
We ablate the design of \sys on Qwen3-8B on one RTX PRO 6000, first for SLO attainment and then for output quality.

\subsection{SLO Attainment}
\label{sec:abl-slo}

Table~\ref{tab:ablation} changes one component of \sys at a time and keeps the rest.

\paragraph{Runtime demotion.}
Block (a) runs every variant on the five-step staircase of Figure~\ref{fig:steps} on the same GPU.
\sys, which lowers the precision of running requests at run time, meets the SLO for more requests than every other variant on both traces.
Adding the admission gate of \sys to FP8 does not stop its preemptions, because the gate decides from the decode step time and cannot know how long an admitted request will grow.
With demotion turned off, \sys at its INT8 base meets the SLO for fewer requests than FP8, because its decode steps are 15 to 21\% longer than those of FP8 at the same batch, so the gate keeps new requests waiting and they miss the SLO through TTFT.
The gain of \sys therefore comes from lowering the KV precision of running requests, not from its engine or its gate.

\sys also meets the SLO for more requests than its own static datatypes (INT4 and K4V2), but part of this gap comes from the prefix cache rather than from the format.
In these runs the prefix cache shares only pages that hold all their INT8 bits, so the two fixed variants get no prefix-cache hits and prefill every prompt in full.
All other rows in the block use the prefix cache, and \sys reuses 72--81\% of prompt tokens because it keeps shared prefix pages at INT8.
These two rows therefore do not isolate the benefit of changing precision at run time.

\paragraph{Latency hook.}

The latency hook allows \sys to demote some of the requests before the KV pool runs out.
Block (b) of Table~\ref{tab:ablation} turns this hook off and caps the pool at 70\% of its size.
\sys then demotes only when a block allocation fails, which happens only once the pool is full.
At the middle load step, demotion cannot always free enough blocks in time, and \sys preempts 483 times.
With the hook, \sys starts demoting as soon as the decode step slows.
Preemptions at the middle load step fall from 483 to 199, and the share of requests that meet the SLO rises from 65\% to 89\%.
Over the whole run, demotions fall from 9,405 to 1,066.

\paragraph{Host tier.}
In Block (c), we remove the host tier cache on the agentic workload.

Without it, \sys still meets the SLO for more requests than FP8 with offloading on both models.
With host tier cache, we observe an 8 to 12 point increase in SLO attainment.

\begin{table}[t]
  \centering
  \caption{Ablations of \sys on one RTX PRO 6000 with Qwen3-8B, and with Ouro-1.4B in block (c). Each block is evaluated with only the corresponding component changed. Block (a) pools the five load steps of Figure~\ref{fig:steps}, and block (b) uses the middle load step with the KV pool capped at 70\% of its size. SLO met is defined as the share of requests that meet the SLO, and preemptions are counted over the scored windows. The first row of each block represents the workloads or models of its columns.}
  \label{tab:ablation}
  \vspace{3pt}
  \footnotesize
  \setlength{\tabcolsep}{3pt}
  \setlength{\aboverulesep}{0pt}\setlength{\belowrulesep}{0pt}\renewcommand{\arraystretch}{1.12}
  \begin{tabular}{@{}l|rr|rr@{}}
    \toprule
    Variant & \multicolumn{2}{c|}{SLO met (\%)} & \multicolumn{2}{c}{Preemptions} \\
    \midrule
    \textit{(a) Runtime demotion} & {\scriptsize\textit{Azure code}} & {\scriptsize\textit{BurstGPT}} & {\scriptsize\textit{Azure code}} & {\scriptsize\textit{BurstGPT}} \\
    FP8 & 30.5 & 18.3 & 10,087 & 7,941 \\
    FP8 + admission gate & 32.9 & 19.2 & 3,508 & 4,007 \\
    \sys at INT8 only & 17.9 & 12.2 & 2,256 & 1,271 \\
    Fixed INT4 & 31.9 & 22.5 & 0 & 0 \\
    Fixed K4V2 & 48.6 & 30.3 & 0 & 0 \\
    \sys & \textbf{57.7} & \textbf{43.8} & 0 & 0 \\
    \textit{(b) Latency hook} & {\scriptsize\textit{Azure code}} &  & {\scriptsize\textit{Azure code}} &  \\
    Memory hook only & 65.2 &  & 483 &  \\
    Memory and latency hooks & \textbf{89.2} &  & 199 &  \\
    \textit{(c) Host tier cache} & {\scriptsize\textit{Qwen3-8B}} & {\scriptsize\textit{Ouro-1.4B}} & {\scriptsize\textit{Qwen3-8B}} & {\scriptsize\textit{Ouro-1.4B}} \\
    FP8 + offload & 73.0 & 69.4 & 15 & 9 \\
    \sys without host tier & 86.8 & 87.1 & 47 & 50 \\
    \sys & \textbf{99.0} & \textbf{94.8} & 13 & 5 \\
    \bottomrule
  \end{tabular}
\end{table}

\subsection[Demotion Order]{Demotion Order}
\label{sec:abl-quality}
\begin{figure}[t]
  \centering
  \includegraphics[width=\columnwidth]{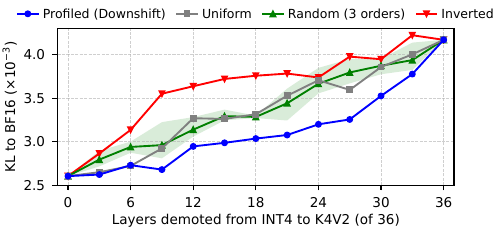} %
  \caption[KL divergence by demotion order]{KL divergence to BF16 KV of Qwen3-8B as more of its 36 layers are demoted from INT4 to K4V2, for each demotion order. At 0 layers every order is the INT4 cache, and at 36 layers every order is K4V2. The random line is the mean of three random orders, and the band spans them.}
  \label{fig:abl-order}
\end{figure}

\paragraph{Profiled layer order.}

\sys demotes layers in the order of an offline damage profile (Section~\ref{sec:nested}).
To isolate this choice, we demote the same number of layers, and thus free the same bytes, in other orders and measure the KL divergence to BF16 KV (Figure~\ref{fig:abl-order}).
The profiled order gives a lower divergence than every random order at every point, and the inverted order, which demotes the most sensitive layers first, gives the highest at most points.
At 9, 18 and 27 demoted layers, the profiled order adds 37--79\% less divergence on top of the INT4 cache than random orders.

\subsection{Sensitivity}
\begin{figure}[t]
  \centering
  \includegraphics[width=\linewidth]{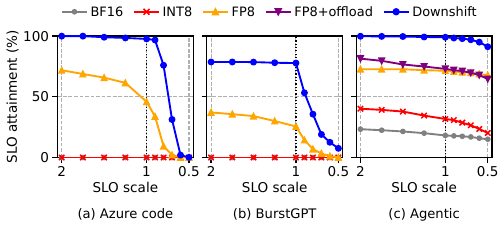} %
  \caption{SLO attainment of Qwen3-8B on one RTX PRO 6000 when the TTFT and TPOT bounds are scaled together, for (a) Azure code and (b) BurstGPT at the middle load step and (c) the agentic workload. Scale 1 is the SLO of the main results. In (a) and (b), BF16 and INT8 meet the SLO for no request, so their markers overlap at zero.}
  \label{fig:slo-scale}
\end{figure}

\sys's advantage does not depend on the SLO we chose.
We scale the TTFT and TPOT bounds together and re-score the same runs, to see whether a looser or a tighter SLO changes the comparison (Figure~\ref{fig:slo-scale}).
Looser SLOs do not rescue the other methods.
Even at twice our bounds, no other method meets the SLO for as many requests as \sys does at our bounds.
Under tighter SLOs \sys never falls below the other methods, and on the agentic workload it keeps 91\% of requests within half of our bounds.
On the two traces its attainment drops once the bounds are tightened by 10--20\%, because its admission gate is set for the 100\,ms budget and does not move with the SLO.
The gate threshold of 95\,ms is near the best setting for our SLO.

\section{Limitations}

\paragraph{Sustained overload.}
\sys is built for bursts.
Its deepest rung stores about twice as many tokens as FP8 in the same memory, so when demand stays above that, every running request ends at the deepest rung and \sys falls back to vLLM's preemption.
In the hours of BurstGPT traffic we measured, 99\% of overload episodes stay within twice the pool (Section~\ref{sec:motivation}), but a deployment that is overloaded most of the time still needs more GPUs or stricter admission.
\paragraph{When \sys helps less.}
When the pool is large enough that FP8 rarely preempts, as for Qwen1.5-1.8B on Azure code, \sys performs on par with FP8, with 3.7\% of requests missing the SLO for \sys and 4.2\% for FP8.

\paragraph{Output quality.}
Without deferred verification, demotion changes about 1\% of the tokens of demoted Qwen3-8B requests (Section~\ref{sec:obs-output}), and deployments that need exact outputs can turn on deferred verification.

\paragraph{Scope of the evaluation.}
Every experiment runs on one GPU, and the largest model has 8B parameters.

\section{Related Work}\label{sec:related}

\paragraph{Memory pressure in serving engines.}
vLLM stores the KV cache in fixed-size blocks and, when the blocks run out, preempts a running request by freeing its blocks and later recomputing or swapping them back~\cite{vllm}.
FastServe preempts at the granularity of output tokens and swaps KV to host memory ahead of time~\cite{fastserve}, S$^3$ predicts output lengths to size each allocation~\cite{s3}, and Llumnix migrates running requests between instances to balance load and reduce fragmentation~\cite{llumnix}.
All of them keep the precision of a running request fixed, so a burst that exceeds the pool still ends in a preemption or a swap.

\paragraph{KV cache quantization.}
Most KV quantization methods choose one format before serving starts.
KIVI quantizes keys per channel and values per token to 2 bits~\cite{kivi}, QServe co-designs 4-bit KV with its kernels~\cite{qserve}, TurboQuant rotates vectors before scalar quantization~\cite{turboquant}, and Kitty keeps a few key channels at higher precision in a 2-bit cache~\cite{kitty}.

MorphServe swaps in quantized weight layers and resizes the KV cache at run time when load rises~\cite{morphserve}.
\sys instead lowers the precision of KV that running requests have already produced, reclaims the memory without copying, and starts from an INT8 base that stays closer to BF16 than FP8.
Nested integer codes whose high-order bits form valid lower-precision codes have been used for weights~\cite{matquant,anyprecision} and for KV in speculative decoding~\cite{quantspec,lynx}.
\sys uses such a code to reclaim memory, by placing the bits it drops in their own blocks so that a demotion returns whole blocks to the allocator.

\paragraph{Mixed-fidelity KV.}
ElasticKV starts from the question of whether execution needs the target KV fidelity, and it lets a request keep decoding from an 8-bit truncation of its FP16 KV when the scheduler runs short of blocks~\cite{elastickv}.
We argue that the KV datatype of a running request must be a system primitive that the engine can change at run time, because an engine with a fixed datatype either runs out of memory and preempts or lets the batch grow until each decode step reaches the TPOT budget.
\sys therefore moves requests across INT8, INT4 and K4V2 in response to both memory and decode latency, while ElasticKV demotes in one step and only when blocks run short.
\sys also frees the dropped bit planes in place without a copy, whereas ElasticKV packs pairs of blocks by copying them and restores the dropped bytes from a host backup.
With deferred verification, \sys can return exactly the tokens of its INT8 base, while ElasticKV keeps the tokens it generated at lower fidelity.
We evaluated two of its design choices.
 We found that demoting only on a block shortage meets the SLO for 65\% of requests instead of 89\% (Table~\ref{tab:ablation}), and reclaiming by copy needs 1.5\,GB of free memory to free 1.2\,GB (Figure~\ref{fig:reclaim-cost}).

\paragraph{Speculative decoding.}
Speculative decoding drafts tokens with a cheaper model and verifies them with the target model to decode faster~\cite{specdecode}, so it needs extra GPU memory for the draft.
QuantSpec drafts from the upper 4 bits of an 8-bit KV cache and verifies with all 8 bits~\cite{quantspec}, and Lynx starts decoding from the upper bits of the KV cache while the lower bits are still in transit from the prefill server~\cite{lynx}.
Both keep every bit of the KV cache in GPU memory and use the low-precision view only to lower latency.
When memory runs short, \sys frees the low-order bits of running requests so that they keep decoding instead of being preempted, and it verifies only the requests it demoted, after the pressure passes.

\section{Conclusion}

\sys lowers the KV precision of running requests when KV demand bursts, so that they keep decoding instead of being preempted.
On five models and three workloads, the default \sys lies on the Pareto frontier of SLO violations and output quality among all the systems we compared, and it has fewer SLO violations than FP8 in every combination.
Deployments that need the output of the base precision can turn on deferred verification, which re-checks the held tokens after a burst so that every emitted token is identical to that of INT8.

More broadly, an LLM serving engine has to balance the KV memory limit against the KV compute limit.
The KV datatype sets the arithmetic intensity of decode attention, so a high-precision cache reaches the memory limit first and a low-precision cache reaches the compute limit first.
The ridge point, where the two limits meet, differs from one GPU to another.
It also moves when other models share the GPU and the KV memory budget changes.
A fixed datatype can match the ridge point for one GPU and one workload at best.
An engine that changes the KV datatype of running requests can follow the ridge point when the GPU, the workload or the memory budget changes.

\textbf{Future work:} Edge devices differ in memory and compute, so each has its own ridge point. KV datatype aware methods could serve them all without a per-device KV format. Also, large clusters mix GPUs and loads with different ridge points, and extending \sys's idea to cluster-level serving could make the whole cluster datatype-aware.

\bibliographystyle{plain}
\bibliography{refs}

\clearpage
\onecolumn
\appendix
This appendix gives the results of every combination of model, workload and GPU behind Section~4.2, the accuracy measurements behind the Quality paragraph in Section~4.2, and the model of the ridge point behind Section~2.3.
All results use the SLO of Section~4, a TTFT of at most 2\,s and a mean TPOT of at most 100\,ms.

\section{Full Results}\label{sec:s-full}

\begin{figure}[p]
  \centering
  \includegraphics[width=\textwidth]{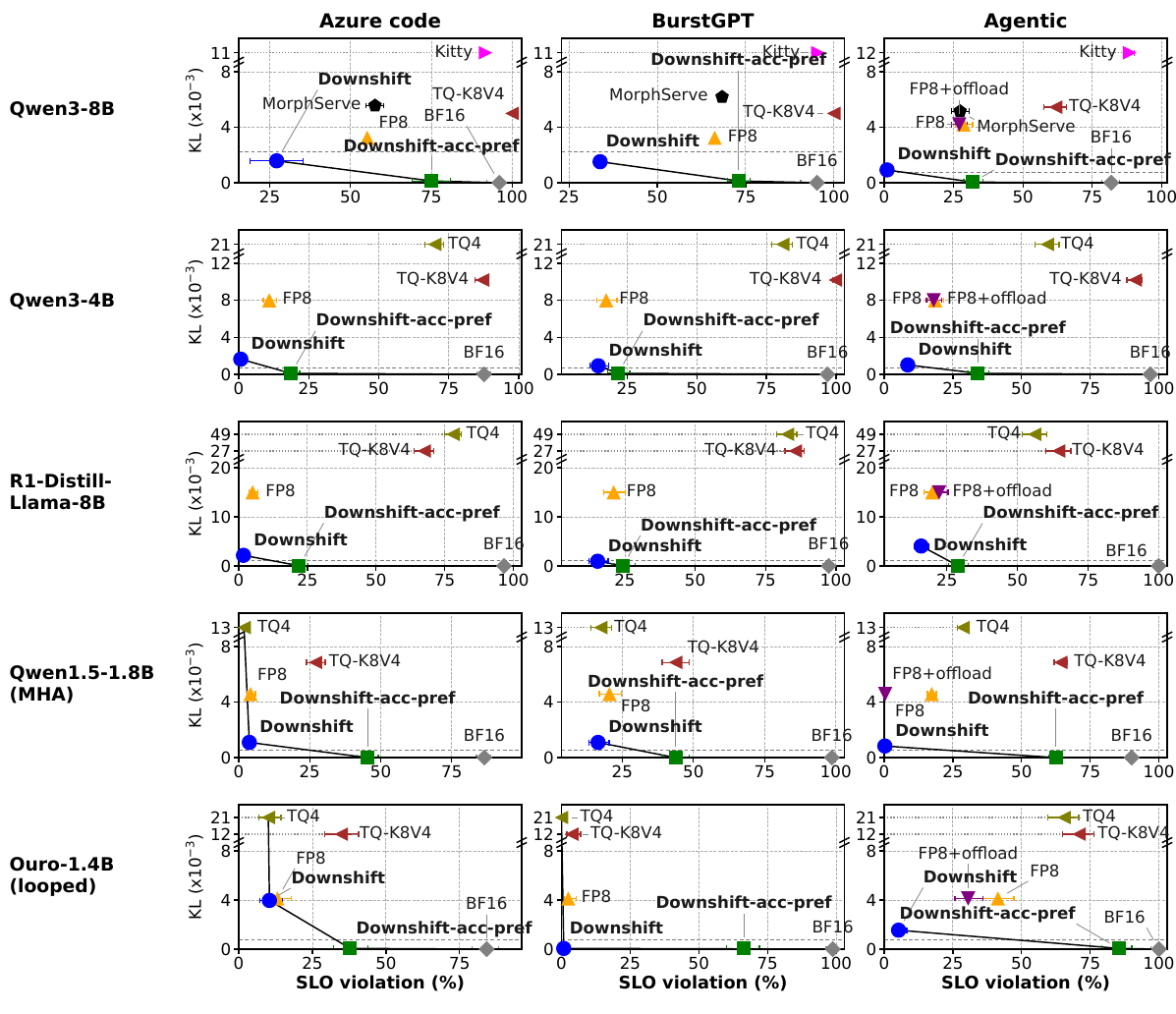} %
  \caption{SLO violation and output quality of all five models on the three workloads on one RTX PRO 6000, drawn like Figure~6. Each panel plots, for every system, its KL divergence from BF16 KV against the share of requests that miss the SLO, so lower left is better. The dashed grey line marks the KL between two BF16 runs, and the black line marks the Pareto frontier. Points above the break in the y axis sit at their KL, which the axis labels. TQ4 is TurboQuant's 4-bit format. On the agentic workload \sys uses its host tier, and FP8+offload offloads to the same amount of host memory. The Qwen3-8B trace panels pool all three load steps.}
  \label{fig:s-grid}
\end{figure}

\begin{figure}[p]
  \centering
  \includegraphics[width=\textwidth]{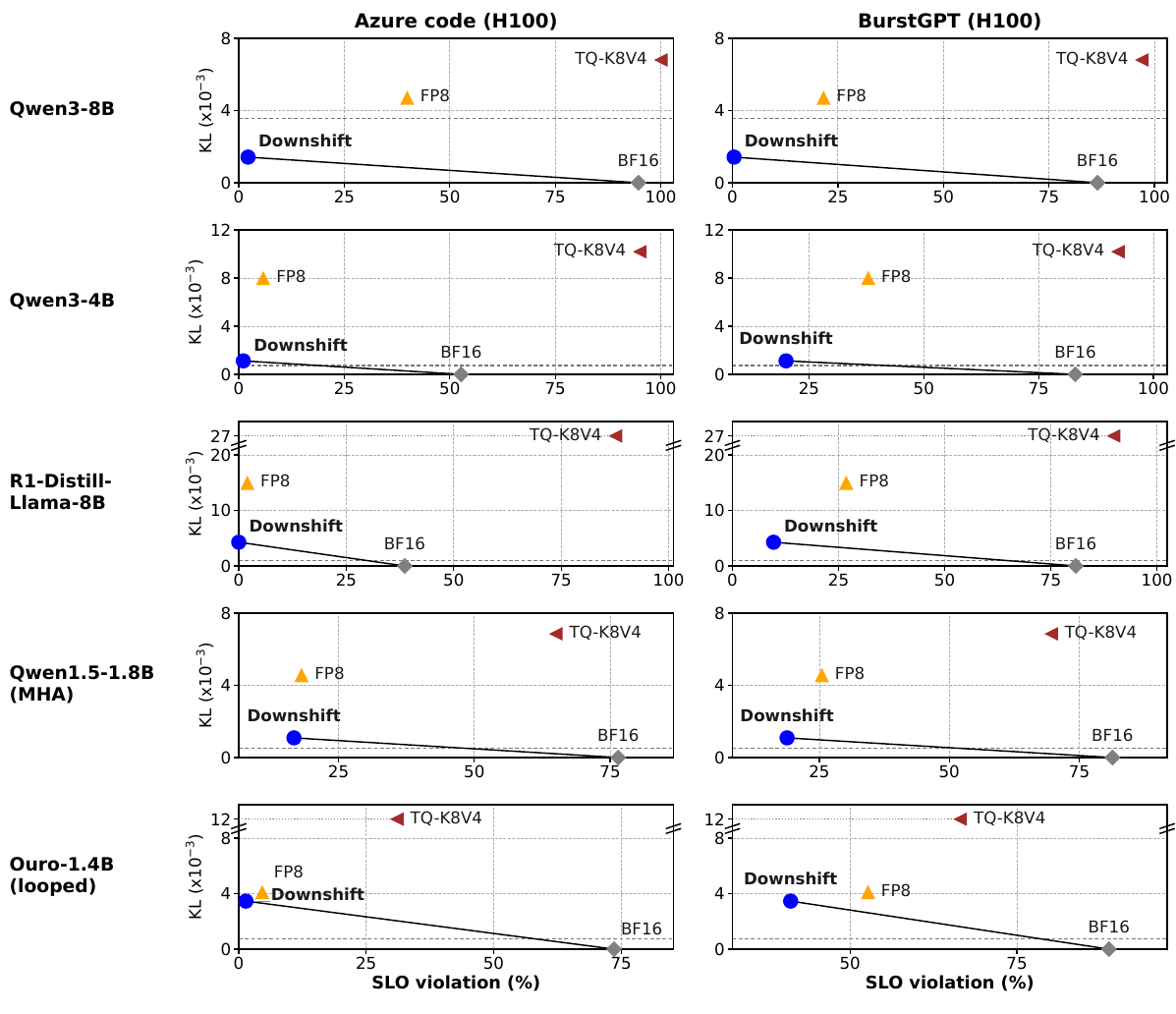} %
  \caption{SLO violation and output quality on the H100 for all five models on Azure code and BurstGPT, drawn like Figure~\ref{fig:s-grid} from the runs of Table~\ref{tab:s-h100}. The H100 runs have no \sys-acc-pref point. For the four smaller models the KL of \sys comes from the RTX PRO 6000 runs, so these panels are not part of the Pareto statement of Section~4.2.}
  \label{fig:s-grid-h100}
\end{figure}

\begin{figure}[!tbp]
  \centering
  \includegraphics[width=0.86\textwidth]{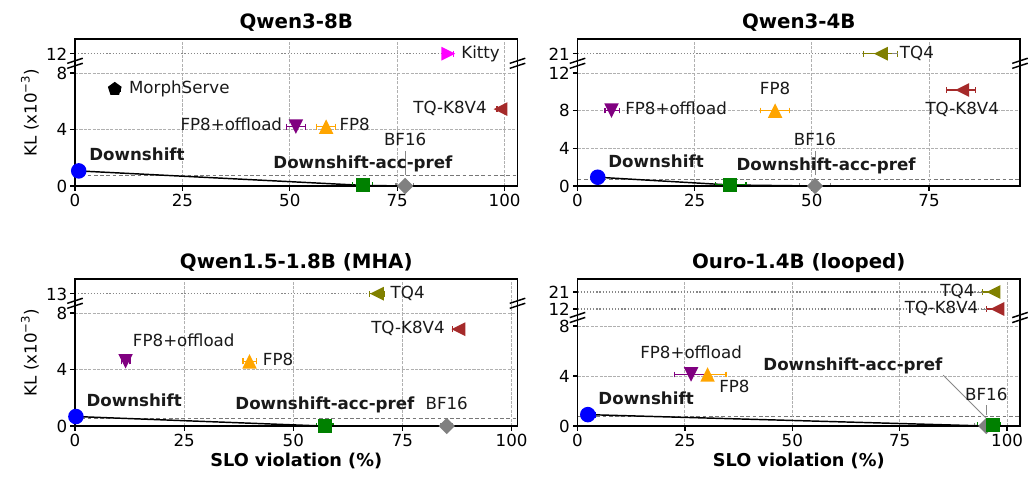}
  \caption{SLO violation and output quality of the agentic workload on the H200, drawn like Figure~\ref{fig:s-grid} from the runs of Table~\ref{tab:s-hopper}. Here \sys uses its host tier, except for Qwen3-8B.}
  \label{fig:s-grid-h200}
\end{figure}

On the RTX PRO 6000, \sys has fewer SLO violations than FP8 and a lower KL divergence to BF16 KV in all 15 combinations of model and workload (Table~\ref{tab:s-rtx}, Figure~\ref{fig:s-grid}).
On the H100, \sys has fewer SLO violations than FP8 in all ten combinations of model and trace workload (Table~\ref{tab:s-h100}, Figure~\ref{fig:s-grid-h100}).
Table~\ref{tab:s-hopper} and Figure~\ref{fig:s-grid-h200} add the five agentic runs on the Hopper GPUs.
The Pareto statement of Section~4.2 covers the 20 combinations in which both SLO violations and KL divergence were measured.
These are the 15 runs of Table~\ref{tab:s-rtx} and the five agentic runs of Table~\ref{tab:s-hopper}.
All three figures are drawn like Figure~6.

\begin{table}[H]
  \centering
  \footnotesize
  \setlength{\tabcolsep}{5pt}
  \renewcommand{\arraystretch}{1.2}
  \caption{Results for all 15 combinations of model and workload on the RTX PRO 6000. The upper half gives the share of requests that miss the SLO (\%). The lower half gives the KL divergence of each system's next-token distribution from that of BF16 KV ($\times 10^{-3}$), computed as in Section~4.1. Lower is better in both halves. FP8 uses prefix caching. TQ4 is TurboQuant's 4-bit KV format, which we did not run with Qwen3-8B. On the agentic workload \sys also uses its host tier. For Qwen3-8B, the Azure code and BurstGPT numbers cover all three load steps, while Figure~6 leaves out the highest one.}
  \label{tab:s-rtx}
  \vspace{5pt}
  \begin{tabular}{@{}lccccccccc@{}}
    \toprule
    & \multicolumn{3}{c}{Azure code} & \multicolumn{3}{c}{BurstGPT} & \multicolumn{3}{c}{Agentic} \\
    \cmidrule(lr){2-4}\cmidrule(lr){5-7}\cmidrule(l){8-10}
    Model & \sys & FP8 & TQ4 & \sys & FP8 & TQ4 & \sys & FP8 & TQ4 \\
    \midrule
    \multicolumn{10}{@{}l}{\emph{SLO violation (\%)}} \\
    Qwen3-8B & 27.1 & 55.2 & -- & 33.8 & 66.2 & -- & 1.0 & 28.6 & -- \\
    Qwen3-4B & 0.7 & 10.9 & 70.0 & 14.7 & 17.5 & 80.9 & 8.6 & 18.5 & 59.4 \\
    R1-Llama-8B & 1.7 & 5.0 & 78.0 & 15.4 & 21.0 & 82.7 & 15.9 & 19.8 & 56.0 \\
    Qwen1.5-1.8B & 3.7 & 4.2 & 1.9 & 16.5 & 20.6 & 17.5 & 0.2 & 17.3 & 28.7 \\
    Ouro-1.4B & 10.4 & 13.1 & 10.0 & 0.8 & 2.5 & 0.0 & 5.2 & 41.4 & 65.4 \\
    \midrule
    \multicolumn{10}{@{}l}{\emph{KL divergence ($\times 10^{-3}$)}} \\
    Qwen3-8B & 1.58 & 3.24 & -- & 1.52 & 3.24 & -- & 0.92 & 4.20 & -- \\
    Qwen3-4B & 1.64 & 8.00 & 20.6 & 0.93 & 8.00 & 20.6 & 1.02 & 8.00 & 20.6 \\
    R1-Llama-8B & 2.16 & 14.98 & 48.5 & 0.96 & 14.98 & 48.5 & 4.06 & 14.98 & 48.5 \\
    Qwen1.5-1.8B & 1.09 & 4.57 & 13.3 & 1.09 & 4.57 & 13.3 & 0.83 & 4.57 & 13.3 \\
    Ouro-1.4B & 3.96 & 4.12 & 21.4 & 0.06 & 4.12 & 21.4 & 1.54 & 4.12 & 21.4 \\
    \bottomrule
  \end{tabular}
\end{table}

\begin{table}[H]
  \centering
  \footnotesize
  \setlength{\tabcolsep}{6pt}
  \renewcommand{\arraystretch}{1.2}
  \caption{SLO violation (\%) of all ten trace combinations on the H100. FP8 uses prefix caching.}
  \label{tab:s-h100}
  \vspace{5pt}
  \begin{tabular}{@{}lcccc@{}}
    \toprule
    & \multicolumn{2}{c}{Azure code} & \multicolumn{2}{c}{BurstGPT} \\
    \cmidrule(lr){2-3}\cmidrule(l){4-5}
    Model & \sys & FP8 & \sys & FP8 \\
    \midrule
    Qwen3-8B & 2.2 & 39.9 & 0.4 & 21.6 \\
    Qwen3-4B & 1.1 & 5.8 & 20.0 & 37.9 \\
    R1-Llama-8B & 0.0 & 2.0 & 9.7 & 26.8 \\
    Qwen1.5-1.8B & 16.8 & 18.2 & 18.8 & 25.5 \\
    Ouro-1.4B & 1.4 & 4.6 & 41.1 & 52.7 \\
    \bottomrule
  \end{tabular}
\end{table}

\begin{table}[H]
  \centering
  \footnotesize
  \setlength{\tabcolsep}{6pt}
  \renewcommand{\arraystretch}{1.2}
  \caption{Results for the five agentic runs on the Hopper GPUs, read as in Table~\ref{tab:s-rtx}. FP8 uses prefix caching, and FP8+offload also moves evicted KV to host memory. On the H200, \sys uses its host tier for Qwen3-4B, Qwen1.5-1.8B and Ouro-1.4B, in separate runs at the same load. The Qwen3-8B runs use \sys without its host tier. We did not run FP8+offload on the H100.}
  \label{tab:s-hopper}
  \vspace{5pt}
  \begin{tabular}{@{}llcccccc@{}}
    \toprule
    & & \multicolumn{3}{c}{SLO violation (\%)} & \multicolumn{3}{c}{KL divergence ($\times 10^{-3}$)} \\
    \cmidrule(lr){3-5}\cmidrule(l){6-8}
    GPU & Model & \sys & FP8 & FP8+offload & \sys & FP8 & FP8+offload \\
    \midrule
    H200 & Qwen3-8B & 0.9 & 58.5 & 51.4 & 1.07 & 4.20 & 4.20 \\

    H200 & Qwen3-4B & 4.3 & 42.2 & 7.3 & 0.93 & 8.00 & 8.00 \\
    H200 & Qwen1.5-1.8B & 0.2 & 40.0 & 11.6 & 0.67 & 4.57 & 4.57 \\
    H200 & Ouro-1.4B & 2.4 & 30.3 & 26.4 & 0.91 & 4.12 & 4.12 \\
    H100 & Qwen3-8B & 0.2 & 17.3 & -- & 0.80 & 4.20 & -- \\
    \bottomrule
  \end{tabular}
\end{table}

\section{Accuracy of Served Outputs}\label{sec:s-served}

\paragraph{Each rung on its own.}
Held at one KV format and without load, no format is distinguishable from BF16 on any of the four reasoning models, including K4V2, the deepest rung of \sys (Table~\ref{tab:s-rungs}).
For this test we serve the 404 MLPerf DS-R1 items without load and keep every request at one format, so that each rung of \sys is measured on its own.
Every paired 95\% confidence interval against BF16 contains zero.
With 404 items these intervals are about 3 to 4 points wide on each side, so a smaller loss cannot be resolved, and we do not rank the formats.

\begin{table}[H]
  \centering
  \footnotesize
  \setlength{\tabcolsep}{5pt}
  \renewcommand{\arraystretch}{1.2}
  \caption{Exact-match accuracy (\%) on the 404 MLPerf DS-R1 items. Each row holds every request at one KV format, with no serving load.}
  \label{tab:s-rungs}
  \vspace{5pt}
  \begin{tabular}{@{}lrrrr@{}}
    \toprule
    KV format & Qwen3-8B & Qwen3-4B & R1-Llama-8B & Ouro-1.4B \\
    \midrule
    BF16 & 55.4 & 42.3 & 42.8 & 40.3 \\
    FP8 & 56.2 & 44.3 & 44.1 & 41.1 \\
    INT8 & 53.7 & 42.1 & 42.8 & 40.3 \\
    TurboQuant K8V4 & 52.7 & 42.1 & 42.8 & 38.6 \\
    \midrule
    \multicolumn{5}{@{}l}{\emph{\sys rungs}} \\
    INT8 base & 54.5 & 41.1 & 39.6 & 40.8 \\
    INT4 & 52.5 & 40.4 & 44.6 & 41.1 \\
    K4V2 & 55.4 & 41.6 & 44.8 & 41.1 \\
    \bottomrule
  \end{tabular}
\end{table}

\paragraph{Served outputs.}
Under load, the accuracy of the answers that \sys served stays within $-1.4$ to $+0.3$ points of FP8 (Section~4.2, Table~\ref{tab:s-served}). Every serving run saved the output of each request, and we score it with the MLPerf rule of Table~\ref{tab:s-rungs}. We compare two runs request by request. Both requests of a pair have the same prompt and the same arrival time, and we keep only the requests that completed in both runs. The $p$-values in Table~\ref{tab:s-served} come from an exact McNemar test. We also compute a 95\% confidence interval for each difference by a bootstrap over the MLPerf items with 10,000 resamples. The table omits the intervals and marks with an asterisk the one pair whose interval excludes zero.

\begin{table}[H]
  \centering
  \footnotesize
  \setlength{\tabcolsep}{5pt}
  \renewcommand{\arraystretch}{1.15}
  \caption{Exact-match accuracy of served requests, compared between pairs of runs over the requests that both runs completed. Each row is one comparison. $\Delta$ is the difference in points, $p$ the McNemar $p$-value and $n$ the number of paired requests. The asterisk marks the only \sys{} $-$ FP8 pair whose 95\% confidence interval excludes zero. The five-step runs are those of Figure~7. Builds A and B are two builds of \sys{} from the evaluation, and build B is the final one. A dash marks a value we did not compute.}
  \label{tab:s-served}
  \vspace{5pt}
  \begin{tabular}{@{}lrrr@{}}
    \toprule
    Comparison & $\Delta$ (points) & $p$ & $n$ \\
    \midrule
    \multicolumn{4}{@{}l}{\emph{Azure code, five steps}} \\
    \quad \sys{} $-$ FP8 & $-1.4^{*}$ & .006 & 4,691 \\
    \quad \sys{} $-$ FP8 with gate & $-0.8$ & .11 & 4,877 \\
    \quad \sys{} $-$ its INT8 base & $-0.5$ & .34 & 4,038 \\
    \quad FP8 $-$ FP8 (rerun) & $-0.6$ & -- & -- \\
    \multicolumn{4}{@{}l}{\emph{BurstGPT, five steps}} \\
    \quad \sys{} $-$ FP8 & $+0.1$ & .96 & 4,262 \\
    \quad \sys{} $-$ FP8 with gate & $+0.6$ & .30 & -- \\
    \quad \sys{} $-$ its INT8 base & $-0.2$ & .74 & -- \\
    \quad FP8 $-$ FP8 (rerun) & $-0.4$ & -- & -- \\
    \multicolumn{4}{@{}l}{\emph{Azure code, three steps, build A}} \\
    \quad \sys{} $-$ FP8 & $-0.5$ & .42 & 2,825 \\
    \quad \sys-acc-pref $-$ FP8 & $+0.5$ & .53 & 2,369 \\
    \quad FP8 $-$ FP8 (rerun) & $-0.3$ & -- & -- \\
    \multicolumn{4}{@{}l}{\emph{BurstGPT, three steps, build A}} \\
    \quad \sys{} $-$ FP8 & $+0.3$ & .67 & 2,499 \\
    \quad FP8 $-$ FP8 (rerun) & $+0.1$ & -- & -- \\
    \multicolumn{4}{@{}l}{\emph{Azure code, three steps, build B}} \\
    \quad \sys{} $-$ FP8 & $-0.9$ & -- & -- \\
    \multicolumn{4}{@{}l}{\emph{BurstGPT, three steps, build B}} \\
    \quad \sys{} $-$ FP8 & $-0.1$ & -- & -- \\
    \bottomrule
  \end{tabular}
\end{table}

In five of the six comparisons with FP8, the confidence interval contains zero.
The exception is the five-step Azure code run, where \sys is 1.4 points below FP8.
In that run, \sys is within noise of FP8 with the same admission gate and of its own INT8 base without demotion, and two FP8 runs differ by 0.6 points.
Absolute accuracy is 58 to 61\% in every run.

Demotion changes final answers about as often as switching KV formats does.
Two FP8 runs already disagree on 11 to 17\% of answers, because greedy decoding depends on how requests are batched, and their output texts are identical for at most 18\% of requests.
Requests that \sys demoted change their answer relative to FP8 for 17.0 to 18.7\% of requests and relative to its INT8 base for 19.2 to 19.5\%.
Switching from FP8 to the INT8 base without demotion changes 18.8\% of answers.

\section{Ridge-Point Model}\label{sec:s-ridge}
We model the two limits of Section~2.3 following the decode cost model of Pope et al.\ (MLSys 2023), the roofline analysis of Yuan et al.\ (2024) and of QServe, and the two batch limits of SLO-aware batching by Pang et al.\ (2025).
Let $N$ requests run with $\bar{L}$ KV tokens each on average, stored at $\beta$ bits per value, and let $v$ be the number of KV values per token and $M$ the bytes of KV memory.
The KV memory limit is the number of requests whose KV fits in memory,
\begin{equation}
N_{\text{mem}}(\beta) = \frac{8M}{v\beta\bar{L}}.
\end{equation}
A decode step takes $t = t_0 + N t_{\text{req}} + N\bar{L}\,t_{\text{kv}}$, where $t_0$ is a fixed cost per step, $t_{\text{req}}$ is the cost of one request in the weight GEMMs, and $t_{\text{kv}}$ is the cost of reading one token of KV in attention.
Under a TPOT budget $\tau$, the KV compute limit is
\begin{equation}
N_{\text{comp}} = \frac{\tau - t_0}{t_{\text{req}} + \bar{L}\,t_{\text{kv}}},
\end{equation}
and the two limits meet at the ridge point
\begin{equation}
\beta^\star = \frac{8M}{v(\tau - t_0)}\left(\frac{t_{\text{req}}}{\bar{L}} + t_{\text{kv}}\right).
\label{eq:s-ridge}
\end{equation}
A cache with more bits than $\beta^\star$ runs out of memory first, and a cache with fewer bits reaches the TPOT budget first, so fewer bits only lose quality.
Every term of Equation~\ref{eq:s-ridge} moves the ridge point.
The GPU sets $t_0$, $t_{\text{req}}$ and $t_{\text{kv}}$ through its compute rate and memory bandwidth, the model sets $v$ and $t_{\text{req}}$, the requests set $\bar{L}$, and other models on the same GPU set $M$.
Prior analyses use such models to choose a batch size (Pang et al.) or a fixed KV precision before serving (Singh, The KV Cache Is the New Memory Wall, 2026).
We instead ask which precision makes the two limits meet, and this precision changes while the engine runs.

\paragraph{Measured ridge points.}
We fit $t_0$, $t_{\text{req}}$ and $t_{\text{kv}}$ by least squares on the 10-second windows of each run in which no request was preempted and the pool was not full, taking $N$ from the engine, $\bar{L}$ from the request records and the step time from the token rate.
The fits explain 84 to 97\% of the variance of the step time.
Attention reads every request's full context, while shared prompt blocks are stored once, so we use the full context in $t$ and the unique tokens in $N_{\text{mem}}$.
For Qwen3-8B on the RTX PRO 6000, the median ridge point over the windows of a run is 5.9 bits per value on Azure code and 6.0 bits on BurstGPT, and within each trace it moves between about 5 and 8 bits as long and short requests come and go.
For Qwen3-8B on an H200 serving Azure code at three times its base rate, it falls to 4.4 bits, mainly because the H200 spends far less time per request in the weight GEMMs, 0.013\,ms against 0.14 to 0.17\,ms on the RTX PRO 6000.
For Qwen1.5-1.8B and Ouro-1.4B on the RTX PRO 6000, decode steps stay below 60\,ms at the 90th percentile, so the KV compute limit is never reached and the ridge point lies at 2.8 to 3.3 bits.
Stock FP8 thus stores about 1.3$\times$ the bits of the ridge point for Qwen3-8B on the RTX PRO 6000, about 1.8$\times$ on the H200 and more than 2$\times$ for the two smaller models.

\paragraph{Figure 1.}
Each point of Figure~1 is measured on Qwen3-8B on the RTX PRO 6000.
For each KV format, it is the largest mean number of running requests in any 60-second window in which at least 90\% of the arriving requests met the SLO.
The KV memory limit divides the KV pool by the 2,900 KV tokens that a running request holds on average while the FP8 pool is full in the highest load step of both traces.
The KV compute limit is the number of running requests at which a linear fit of TPOT reaches 100\,ms, about 470 requests.
The two limits meet at about 6.4 bits per value at this average context, while the per-window medians above use every window of a run.

\paragraph{Limits of the model.}
The model takes $t_{\text{kv}}$ as one constant per run.
It is therefore most accurate near the ridge point.

\section{Depth of Overload Episodes}\label{sec:s-depth}
Section~2.1 states that 96\% of the overload episodes in busy BurstGPT hours stay within 1.6 times the FP8 pool and 99\% within 2.0 times.
We take the ChatGPT requests of BurstGPT, drop the failed ones, and keep the 73 busiest of its 1,464 hours, the top 5\% by mean KV demand.
BurstGPT predates reasoning models, so we replace each output length with a seeded draw from the 4,388 reference output lengths of MLPerf DeepSeek-R1, capped at 16,384 tokens.
We then compute the KV demand of every second.
Each request is admitted at its arrival time without a memory limit, decodes 30 tokens per second, and holds its prompt and generated tokens until it finishes.
For each hour, the FP8 pool is sized so that the mean demand of that hour fills 60\% of it.
An overload episode is a maximal run of seconds in which the demand exceeds the pool, and its depth is its peak demand divided by the pool.
Of the 165 episodes, 158 stay within 1.6 times the pool and 164 within 2.0 times.

\end{document}